\documentclass[11pt,a4paper]{article}

\usepackage[T1]{fontenc}
\usepackage[utf8]{inputenc}
\usepackage{geometry}
\usepackage{amsmath}
\usepackage{amsthm}
\usepackage[varg]{txfonts}

\usepackage{graphicx}
\usepackage{latexsym}
\usepackage{url}

\usepackage{algorithm}
\usepackage{algorithmic}

\usepackage{enumitem}
\usepackage[hidelinks]{hyperref}

\theoremstyle{plain}
\newtheorem{theorem}{Theorem}

\theoremstyle{definition}
\newtheorem{definition}{Definition}

\newtheorem{proposition}{Proposition}

\newcommand{\pheading}[1]{\par\smallskip\noindent\textbf{#1}\hspace{0.5em}}

\newenvironment{keyword}%
  {\par\medskip\noindent\textbf{Keywords:}\hspace{0.5em}\ignorespaces}%
  {\par\medskip}

\newenvironment{acknowledgment}{\section*{Acknowledgments}}{}

\title{\textsc{PerturbationCity}: Privacy-Preserving Synthetic Video}

\author{%
  Mebae Ushida$^{1,2}$\thanks{ushida.mebae@fujitsu.com} \quad
  Yoshihiro Matsuyama$^{1}$ \quad
  Hiroaki Kikuchi$^{2}$ \\[1ex]
  {\normalsize $^{1}$Fujitsu Limited, Kawasaki, Kanagawa 211--8588, Japan} \\
  {\normalsize $^{2}$Meiji University, Nakano, Tokyo 164--8525, Japan}%
}

\date{}

\begin{document}

\maketitle

\begin{abstract}
 For privacy, videos used for person tracking should be deleted after use,
yet there is demand to retain parts of them for secondary purposes such as behavior analysis.
However, the privacy provided by blurring or skeletonization is hard to quantify,
and gait recognition can identify individuals even from skeletons.
We introduce Video-Indistinguishability, a video-specific instance of differential privacy, 
and propose a method that, with a fixed probability, replaces each person skeleton in a released video segment
with that of a person sampled uniformly at random from the entire video.
Thus, even if an individual is identified from a skeleton,
they can plausibly deny having been at the location at the time of recording,
while the motion of each skeleton is preserved.
We implement the method in \textsc{PerturbationCity}, a synthetic video generation system,
and prove that it satisfies $\epsilon$-Video-Indistinguishability.
Experiments on the PRW dataset show that the relative errors in person counts
decrease from about 22--65\% at $\epsilon = 1$ to below 8\% at $\epsilon = 8$.
Compared with releasing counts by the Laplace mechanism under the same guarantee,
the synthetic video is less accurate for a few pre-specified aggregates but more accurate for 
per-frame counts, and it also supports behavior analysis.
\end{abstract}


\section{Introduction}
Advances in video-based person tracking have enabled videos captured by cameras
to be used in a wide range of applications, such as people-flow analysis.
To protect the privacy of the people captured in such videos,
the videos used for tracking should be deleted promptly after use.
At the same time, there is demand for data analysts and third parties
to reuse parts of these videos for secondary purposes.
For example, when people tend to linger at a particular spot,
aggregate counts alone cannot reveal whether this is because people stop to look at signage
or because the spot is used as a meeting point;
answering such questions requires observing the motions of the people in the video.
Such analyses can inform urban planning and marketing,
and can also be used to verify the effects of nudges.
It is therefore desirable to process parts of the tracking videos
so that they can be securely retained and reused.

Privacy-preserving techniques for video, such as blurring and skeletonization, have long existed.
However, it is difficult to quantify how much privacy these techniques actually provide,
and they are known to suffer from unexpected privacy leaks \cite{mcpherson2016defeating}.
In particular, recent advances in gait recognition have made it possible
to identify individuals even from the movements of skeletonized persons \cite{kikuchi2022vulnerability,toma2023multiple}.
Once an individual is identified, combining the identification with metadata
such as the recording time and location reveals when and where that individual was present.

Against this background, several studies have applied the concept of differential privacy \cite{dwork2006calibrating}
to video to make the level of privacy protection quantifiable \cite{fan2018image, wang2020publishing, wang2020videodp}.
Fan \cite{fan2018image} and Wang et al. \cite{wang2020videodp} proposed techniques that satisfy differential privacy
by perturbing images or videos at the pixel level.
However, unlike records in a typical database, pixels in images and videos are strongly correlated,
so the independence among records assumed by differential privacy does not hold;
Fan \cite{fan2022privacy} later pointed out that the intended privacy may therefore not be guaranteed.
Wang et al. \cite{wang2020publishing}, on the other hand, proposed VERRO,
which replaces each person in a video with a pictogram and perturbs their trajectories,
and quantified its privacy using Object-Indistinguishability, an adaptation of local differential privacy to objects in a video.
However, replacing every person with a single generic pictogram
discards people's motions, which are essential for behavior analysis.

Alternatively, one could release only aggregate statistics, such as the number of persons in each frame,
using the Laplace mechanism~\cite{dwork2006calibrating}.
However, a video is a time series in which each person appears in many consecutive frames.
If the count in each frame is protected with a privacy parameter $\epsilon_c$,
a person who appears in $L$ frames is protected only with $L \cdot \epsilon_c$;
conversely, protecting each person with $\epsilon$ requires noise
that grows linearly with the number of frames (Section~\ref{sec:vi}).
Moreover, released counts cannot reveal how people behave.

In this paper, rather than aiming to completely prevent identification from skeletons,
we obscure the link between an identified individual
and the time and location at which they appeared in the video.\footnote{%
  Since individuals may still be identified from their skeletons, the synthetic video 
  may constitute personal data under the GDPR and personal information under 
  Japan's Act on the Protection of Personal Information. 
  The proposed method is a technical safeguard and does not exempt the use of the 
  synthetic video from the obligations under these laws.}
Hence, if an adversary cannot be confident that an identified person
actually appeared in the video at that time,
the individual retains plausible deniability of having been at that location at that time.

Based on this idea, we propose a method that protects the privacy of individuals in videos
while enabling behavior analysis.
The proposed method extracts a segment of the captured video for release,
skeletonizes the persons in it, and, with a fixed probability,
replaces each person skeleton with that of a person sampled uniformly at random
from all persons in the video captured by the same camera.
Since each replacement covers the entire sequence of motions
from when a person enters the frame until they leave it,
the motion of each skeleton and the time at which each person enters the scene are preserved.
Skeleton-based action recognition methods have been proposed in \cite{duan2022revisiting,yan2018spatial}, among others,
demonstrating that behavior analysis is feasible even from skeletonized videos.
Furthermore, to quantify the privacy guaranteed by the proposed method,
we define Video-Indistinguishability, i.e., differential privacy that protects
each person's entire appearance in the scene rather than a single frame.

Our contributions are as follows:
\begin{itemize}
  \item We define neighboring videos such that differential privacy protects the link between
        an identified individual and the time and location of their appearance,
        call the resulting notion Video-Indistinguishability,
        and relate it to frame-level differential privacy.
  \item We propose a synthetic video generation algorithm that replaces each person skeleton
        in the released segment, with a fixed probability,
        with that of a person sampled uniformly at random from the entire video,
        and build \textsc{PerturbationCity}, a system that generates synthetic videos from tracking results.
  \item We prove that the proposed algorithm satisfies $\epsilon$-Video-Indistinguishability,
        where $\epsilon$ is determined by the replacement probability and the number of persons in the video,
        and show that it corresponds to the generalized randomized response
        applied to each person in the released segment.
  \item We evaluate the synthetic videos on the PRW dataset \cite{zheng2016person}
      and show that the relative errors in person counts fall below 8\% at $\epsilon = 8$.
      When only person counts are needed, the same guarantee can also be achieved
      by releasing the counts directly with the Laplace mechanism;
      compared with this approach, the synthetic videos are less accurate
      for a few pre-specified aggregates but more accurate for per-frame counts,
      and they also support behavior analysis.
\end{itemize}

\section{Preliminaries}
\label{sec:prelim}

Differential privacy \cite{dwork2006calibrating} provides a rigorous guarantee that the output of a randomized mechanism
does not depend significantly on any single record in its input.
Two datasets $D$ and $D'$ are said to be \emph{neighboring}
if they contain the same number of records and differ in exactly one record.

\begin{definition}[$\epsilon$-Differential Privacy]
\label{def:dp}
A randomized mechanism $\mathcal{M}$ satisfies $\epsilon$-differential privacy
if, for any pair of neighboring datasets $D$ and $D'$
and any set of outputs $S \subseteq \mathrm{Range}(\mathcal{M})$,
\[
  \Pr[\mathcal{M}(D) \in S] \le e^{\epsilon} \Pr[\mathcal{M}(D') \in S].
\]
\end{definition}

The parameter $\epsilon$ controls the strength of the guarantee:
the smaller $\epsilon$ is, the harder it is for an adversary observing the output
to tell whether the input was $D$ or $D'$.
In Section~\ref{sec:vi}, we apply this notion to videos by regarding 
each entry of a person into the scene as a record.

\section{Problem Definition}
\label{sec:problem}

\subsection{System Model and Assumptions}
\label{sec:model}
We consider a \emph{data processor} who operates a fixed-point camera
and holds a video $V_{All}$ of a certain length,
together with the tracking information obtained from it by a person tracking system.
The data processor selects only a part of $V_{All}$, which we call the \emph{released segment},
and releases a synthetic video generated from it
to \emph{data recipients}, such as data analysts or third parties,
together with metadata such as the recording location and time.
We refer to the remaining part of $V_{All}$ as the \emph{non-released segment}.
The data recipients aim to analyze where in the scene and how people behave, for example, where people tend to stop and what they do there, such as whether they are waiting for someone or looking at signage, which may be inferred from cues such as the direction they face.
We assume that the data processor and the tracking system are trusted, i.e., we consider the central model.

\subsection{Threat Model}
\label{sec:threat}
The adversary is any party that obtains the synthetic video, including the data recipients,
and observes the synthetic video and its metadata.
We assume the worst case in which the adversary can identify any individual from their skeleton,
for example, by gait recognition \cite{kikuchi2022vulnerability,toma2023multiple}.
The adversary knows the synthetic video generation algorithm, its parameter $p$,
and the number of persons $N$ in $V_{All}$,
but has no access to the non-released segment.
The adversary's goal is to gain confidence that a target individual identified in the synthetic video
actually appeared at the recording location during the released segment.
Since skeletons are replaced only with those from the same camera,
our method does not hide the fact that an individual visited the recording location
at some point during the recording period;
we discuss this limitation in Section~\ref{sec:discussion}.

\subsection{Video-Indistinguishability}
\label{sec:vi}
Let $P$ denote the frame range of the released segment,
and let $ID_{All}$ be the set of all $N$ persons appearing in $V_{All}$.
Let $n$ be the number of persons appearing in $P$,
including those already in the scene at the beginning of $P$.
Each such person enters the scene at their initial frame,
i.e., the first frame in which they appear in $V_{All}$,
which precedes $P$ for those already in the scene at its beginning.
We call each such entry a \emph{slot},
which begins at the initial frame and is occupied by the person who enters there.
Thus, $P$ contains exactly $n$ slots, one for each person rather than for each position in the frame.
We define neighboring videos with respect to $P$ as follows.

\begin{definition}[Neighboring Videos]
\label{def:neighbor}
Two videos $V_{All}$ and $V'_{All}$ are \emph{neighboring with respect to $P$}
if the following conditions hold:
(i) they contain the same set of persons,
and every person has the same person skeleton in both videos;
(ii) there is a one-to-one correspondence between their slots
such that corresponding slots have the same initial frame; and
(iii) corresponding slots are occupied by the same person except for exactly one pair,
which is occupied by $id_T$ in $V_{All}$ and by $id'_T$ in $V'_{All}$, where $id_T \ne id'_T$.
\end{definition}

For example, $V'_{All}$ is obtained from $V_{All}$ by exchanging the appearance of a person $id_T$ in $P$
with that of a person $id'_T$ outside $P$.
Since the synthetic video reveals when each slot begins,
we treat the timing of slots as public and protect only which person occupies each slot.

\begin{definition}[$\epsilon$-Video-Indistinguishability]
\label{def:vi}
Let $\mathcal{M}$ be a randomized mechanism that takes a video $V_{All}$ and a released frame range $P$
and outputs $\mathcal{M}(V_{All}, P) \in \mathrm{Range}(\mathcal{M})$.
$\mathcal{M}$ satisfies $\epsilon$-Video-Indistinguishability
if it satisfies $\epsilon$-differential privacy (Definition~\ref{def:dp})
with neighboring datasets replaced by videos neighboring with respect to $P$ (Definition~\ref{def:neighbor}),
i.e., if for any such pair $V_{All}$ and $V'_{All}$ and any set $S \subseteq \mathrm{Range}(\mathcal{M})$,
\[
\Pr[\mathcal{M}(V_{All}, P) \in S] \le e^{\epsilon} \Pr[\mathcal{M}(V'_{All}, P) \in S].
\]
\end{definition}

The output of $\mathcal{M}$ need not be a video.
For Algorithm~\ref{alg:synth} (Section~\ref{sec:algorithm}),
$\mathrm{Range}(\mathcal{M})$ is the set $\mathcal{O}_P$ of all videos of $|P|$ frames,
whereas for the Laplace mechanism in Proposition~\ref{prop:laplace},
it is the set of sequences of $|P|$ noisy counts.

Standard properties of differential privacy, such as post-processing and sequential composition~\cite{dwork2014algorithmic},
hold for Video-Indistinguishability.

Intuitively, an adversary who observes the synthetic video cannot confidently tell
whether the target $id_T$ actually appeared in the released segment or its skeleton was placed there by replacement.
Object-Indistinguishability~\cite{wang2020publishing}, in contrast, adapts local differential privacy to videos:
the video owner randomizes the trajectory of each object, i.e., its presence in each frame and its coordinates,
so that the outputs for any two objects are indistinguishable.
Since it protects where and when each object appears, whereas Video-Indistinguishability protects
which person occupies each slot while preserving the motions and the timing of slots,
their values of $\epsilon$ are not commensurable;
we therefore do not compare with VERRO quantitatively in Section~\ref{sec:eval}.

A common way to apply differential privacy to a time series is to regard two videos as neighboring
if they differ only in one person's appearance in a single frame;
we call differential privacy under this relation frame-level differential privacy.

\begin{proposition}
\label{prop:laplace}
The mechanism that adds Laplace noise of scale $1/\epsilon_c$ independently to the number of persons
in each frame of $P$, either in the whole scene or in a fixed area,
and outputs the resulting $|P|$ noisy counts
satisfies $\epsilon_c$-frame-level differential privacy and $(|P|\cdot\epsilon_c)$-Video-Indistinguishability.
\end{proposition}

\begin{proof}
Frame-level neighbors change this number in only a single frame, by at most one.
Under Definition~\ref{def:neighbor}, it changes by at most one in each of the $|P|$ frames,
and sequential composition~\cite{dwork2014algorithmic} gives $(|P|\cdot\epsilon_c)$-Video-Indistinguishability.
\end{proof}

This bound cannot be improved in general, since exchanging a person who stays throughout $P$
with one who leaves immediately changes the count in almost all frames.
Releasing per-frame counts under $\epsilon$-Video-Indistinguishability thus requires $\epsilon_c = \epsilon/|P|$,
i.e., noise that grows linearly with $|P|$.

\section{PerturbationCity}
\label{sec:method}

\subsection{Overview}
\label{sec:overview}

\begin{figure}[t]
  \centering
  \includegraphics[width=\linewidth]{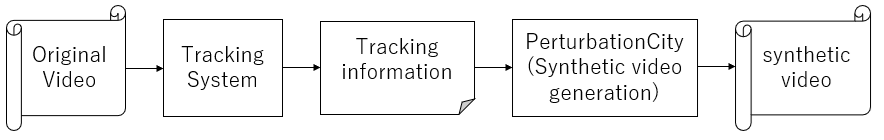}
  \caption{System overview of \textsc{PerturbationCity}.}
  \label{fig:overview}
\end{figure}

Fig.~\ref{fig:overview} shows the system architecture of \textsc{PerturbationCity}.
The data processor first applies a person tracking system to the video $V_{All}$ captured by a fixed-point camera.
The tracking system outputs tracking information,
which associates each person appearing in each frame with a person ID, a person skeleton,
and the person's coordinates in the frame (Section~\ref{sec:data}).
Here, a person skeleton is the skeletonized image sequence of a person,
obtained, for example, by pose estimation.
\textsc{PerturbationCity} takes the tracking information as input
and generates a synthetic video of the released segment.
Only the synthetic video and its metadata are provided to the data recipients;
the original video and the tracking information remain with the data processor
and can be deleted once the synthetic video has been generated.
Since \textsc{PerturbationCity} operates only on the output of the tracking system,
it can be combined with any tracking system that outputs person IDs and person skeletons.

The key idea of \textsc{PerturbationCity} is to perturb \emph{who} appears in the released segment
while preserving \emph{how} people move.
The data processor divides $V_{All}$ into the released segment and the non-released segment.
Each person skeleton in the released segment is then, with probability $p$,
replaced by the person skeleton of a person sampled uniformly at random from all persons in $V_{All}$,
in both the released and non-released segments.
Consequently, even if an individual is identified from a person skeleton in the synthetic video,
the skeleton may have been taken from another part of $V_{All}$,
so the individual retains plausible deniability of having been at the recording location at that time.

Replacement is performed on the entire sequence of a person's motion,
from when the person enters the frame until they leave it,
and the replacing skeleton is drawn starting from the frame in which the original person entered.
As a result, the motion and trajectory of every skeleton in the synthetic video are those of a real person,
and the times at which people enter the scene are preserved.
This enables analyses of what actions people take at which locations
and how people who perform certain actions tend to move.
On the other hand, since a replacing skeleton may stay in the scene for a different duration
or follow a different path than the original one,
the number of persons in each frame or in a specific area may differ from that in the original video;
we evaluate this effect in Section~\ref{sec:eval}.

\subsection{Data Structures}
\label{sec:data}

\begin{figure}[t]
  \centering
  \includegraphics[width=\linewidth]{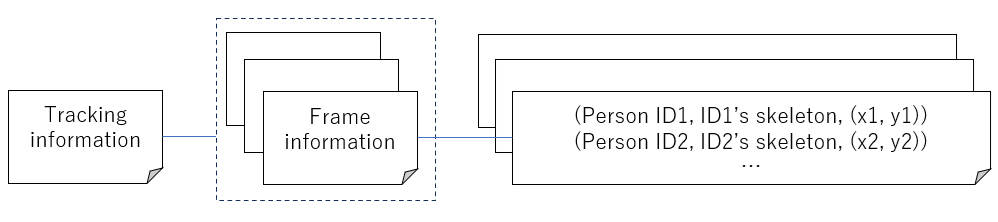}
  \caption{Data model of tracking information.
  The tracking information consists of frame information for each frame,
  each of which is a set of triples of a person ID, a skeleton, and coordinates.}
  \label{fig:datamodel}
\end{figure}

The \emph{tracking information} consists of \emph{frame information} for each frame of $V_{All}$
(Fig.~\ref{fig:datamodel}).
The frame information of a frame is a set of triples,
each consisting of the ID of a person appearing in the frame,
the person's skeleton in that frame, and the person's coordinates in that frame;
the person skeleton of a person is the sequence of these skeletons over the frames in which the person appears.
This is a conceptual data model:
when skeletons are given as the coordinates of keypoints in the frame, as in our experiments,
the coordinates are contained in the skeleton.
From the tracking information, \textsc{PerturbationCity} derives \emph{appearance data},
which records the frames in which each person appears
and thus gives the initial frame of each person and the slots in $P$ (Section~\ref{sec:vi}).
Person skeletons are drawn onto \emph{output frames}, a sequence of frames of the same length as $P$,
which may be blank or may use a static background image of the recording location containing no persons;
the output frames are then converted into the synthetic video $V^*$.

\subsection{Synthetic Video Generation Algorithm}
\label{sec:algorithm}

Algorithm~\ref{alg:synth} shows the synthetic video generation algorithm.

\begin{algorithm}[t]
\caption{Synthetic video generation}
\label{alg:synth}
\begin{algorithmic}[1]
\REQUIRE Tracking information, released frame range $P$, privacy parameter $p$
\ENSURE Synthetic video $V^*$
\STATE Generate the appearance data from the tracking information.
\STATE Generate the output frames from $P$.
\STATE Let $ID = \{id_1, \ldots, id_n\}$ be the persons occupying the slots in $P$,
       and $ID_{All}$ the set of all $N$ persons in $V_{All}$.
\FORALL{$id_i \in ID$}
  \STATE With probability $p$, sample $id_s$ uniformly at random from $ID_{All}$;
         otherwise, let $id_s \leftarrow id_i$.
  \STATE Draw the entire person skeleton of $id_s$ onto the output frames at its original coordinates,
       with its first frame aligned to the initial frame of $id_i$.
\ENDFOR
\STATE Convert the output frames into $V^*$ and output it.
\end{algorithmic}
\end{algorithm}

In line 6, the skeleton of $id_s$ is drawn in its entirety,
from the frame in which that person entered the scene until the frame in which they left it,
starting at the initial frame of the slot,
which precedes the beginning of $P$ if the original person is already in the scene at that time;
only the frames within $P$ are output.
Hence, a replacing skeleton never appears abruptly in the middle of the scene.
This alignment is also essential for privacy:
if replacing skeletons always started at the beginning of $P$,
an original skeleton already in the middle of the scene at that time could be recognized as genuine.
Since each slot independently samples $id_s$ from the whole of $ID_{All}$, possibly with $id_s = id_i$,
the same person skeleton may be drawn in more than one slot;
Section~\ref{sec:privacy} shows that this does not weaken the privacy guarantee.

\section{Privacy Analysis}
\label{sec:privacy}

\subsection{Privacy Guarantee}

\begin{theorem}
\label{thm:vi}
For $0 < p \le 1$, Algorithm~\ref{alg:synth} satisfies $\epsilon$-Video-Indistinguishability with
\[
  \epsilon = \ln\left(1 + \frac{N(1-p)}{p}\right),
\]
where $N$ is the number of persons in $V_{All}$.
\end{theorem}

\begin{proof}
Let $V_{All}$ and $V'_{All}$ be neighboring with respect to $P$,
and let slot $T$ be the slot occupied by $id_T$ in $V_{All}$ and by $id'_T$ in $V'_{All}$.
By line 5 of Algorithm~\ref{alg:synth}, each slot originally occupied by person $o$
independently selects person $s$, whose skeleton is drawn in the slot, with probability
\[
  q_o(o) = (1-p) + p/N, \qquad q_o(s) = p/N \quad (s \neq o).
\]
By Definition~\ref{def:neighbor}, every slot other than slot $T$ has the same original person
and the same candidate set $ID_{All}$ in both videos,
so its probabilities are identical and cancel out in the ratio.
For slot $T$, the probability of selecting $id_T$ is $(1-p) + p/N$ in $V_{All}$ and $p/N$ in $V'_{All}$,
which yields the largest ratio
\[
  \frac{(1-p) + p/N}{p/N} = 1 + \frac{N(1-p)}{p} = e^{\epsilon};
\]
selecting $id'_T$ yields the inverse ratio, and selecting any other person yields a ratio of $1$.
Since the two videos have the same slots and the same person skeletons (Definition~\ref{def:neighbor}),
each assignment of persons to slots yields the same synthetic video in both.
Hence, the bound also holds for every synthetic video $V^*$,
whose probability is the sum over all assignments that yield it, and thus for every set of synthetic videos.
Since Algorithm~\ref{alg:synth} outputs only finitely many synthetic videos,
summing over $V^* \in S$ yields the bound for every set $S \subseteq \mathcal{O}_P$.
\end{proof}

Note that Algorithm~\ref{alg:synth} applies the generalized ($k$-ary) randomized response \cite{warner1965randomized, kairouz2016discrete}
with $k = N$ independently to each slot,
and the bound in Theorem~\ref{thm:vi} coincides with the privacy loss of this mechanism.
Since $\epsilon$ depends on $N$, we regard $N$ as public information;
this is consistent with our neighboring relation,
under which neighboring videos always contain the same number of persons.

Since each slot independently samples a skeleton from all persons in $V_{All}$,
the same skeleton may appear in more than one slot.
An adversary who observes such duplicates learns that at least one of them was placed by replacement,
but gains no additional information about whether $id_T$ actually appeared,
since slots other than slot $T$ contribute identical factors to both probabilities.
\section{Utility Evaluation}
\label{sec:eval}

\subsection{Utility Metrics}

\begin{figure*}[t]
  \centering
  \includegraphics[width=0.8\textwidth]{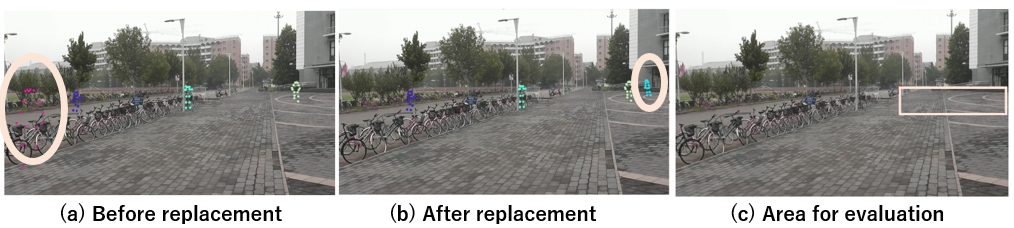}
  \caption{Example of a synthetic video and the area used in the experiments.
  (a) Skeletonized original frame before replacement.
  (b) The same frame after replacement;
  the circled skeleton in (a) is replaced with the circled skeleton in (b).
  (c) The rectangle indicates the area used for the area count error.}
  \label{fig:sample}
\end{figure*}

\label{sec:metrics}
We evaluate the utility of synthetic videos in terms of person counts,
the most basic statistic in people-flow analysis, using the following metrics,
and explain how replacement affects each metric.
Let $V_P$ denote the released segment of the original video before replacement.
Each metric can be computed either per frame or over the entire segment.

We do not define a quantitative metric for action recognition,
which would require action annotations and a recognition model;
instead, Section~\ref{sec:casestudy} presents a qualitative case study of behavior analysis.

\subsubsection{Total Count Error}
\label{sec:tce}

This metric evaluates how the number of persons present at the recording location
changes in the synthetic video.
Following \cite{gursoy2018utility, li2014differentially, wang2023privtrace}, we define it as follows.

\begin{definition}[Total Count Error]
The total count error is defined as
\[
  \mathrm{TCE} = \frac{|c(V_P) - c(V^*)|}{\max\{c(V_P), s\}},
\]
where $c(V_P)$ and $c(V^*)$ denote the number of person skeletons
in the original video of the released segment $V_P$ and in the synthetic video $V^*$, respectively,
counted either per frame or over the entire segment,
and $s$ is a small constant that prevents the denominator from being zero.
\end{definition}

Following \cite{li2014differentially}, we set $s = 1$.
Since Algorithm~\ref{alg:synth} draws one person skeleton for each slot starting at its initial frame,
every person who enters the scene during $P$ is represented by exactly one skeleton in $V^*$.
Hence, the total count error over the entire segment arises only from persons already in the scene at the beginning of $P$:
a replacing skeleton drawn in such a slot may leave the scene before $P$ begins and thus not appear in $V^*$.
Per frame, the error is generally larger,
because a replaced skeleton may stay in the frame for a different duration from the original occupant.
For example, if a person who stays in the frame for a long time
is replaced with one who leaves immediately,
the count decreases in the subsequent frames.
Section~\ref{sec:results} evaluates the total count error both per frame and over the entire segment with respect to $\epsilon$.

\subsubsection{Area Count Error}
\label{sec:ace}
This metric evaluates how the number of persons in a specific area $a$ of the scene
changes in the synthetic video.
A specific area is a region in which data analysts are particularly interested,
such as the area in front of ticket gates or signage when the video captures a station square.

\begin{definition}[Area Count Error]
The area count error for area $a$ is defined as
\[
  \mathrm{ACE}_a = \frac{|c_a(V_P) - c_a(V^*)|}{\max\{c_a(V_P), s\}},
\]
where $c_a(V_P)$ and $c_a(V^*)$ denote the number of person skeletons in area $a$
in $V_P$ and $V^*$, respectively,
counted either per frame or over the entire segment,
and $s = 1$ as above.
\end{definition}

In addition to the effect described for the total count error,
the area count error arises because a skeleton that appeared in area $a$
may be replaced with one that did not, and vice versa.
Section~\ref{sec:results} evaluates the area count error
both per frame and over the entire segment with respect to $\epsilon$.

\label{sec:setup}

\subsection{Synthetic Video Generation from PRW}
\label{sec:prw}

We use the PRW (Person Re-identification in the Wild) dataset \cite{zheng2016person},
which consists of RGB frames annotated with the ID and bounding box of each identified person.
We use the 529 frames captured by a single camera (frames whose names begin with `c1s1') as $V_{All}$;
Fig.~\ref{fig:sample}(c) shows the scene captured by this camera,
where the rectangle indicates the area used for the area count error (Section~\ref{sec:procedure}).
To reproduce the tracking information (Section~\ref{sec:data}),
we estimate the skeletons in each frame using MMPose \cite{mmpose2020}
and assign each skeleton to the person ID whose bounding box contains the largest number of its keypoints,
provided that more than seven keypoints fall inside the box.
Skeletons that cannot be assigned and persons without an ID annotation are excluded.
The resulting $V_{All}$ contains $N = 235$ persons.
The frames are numbered consecutively in temporal order;
note that PRW frames are sampled from the original videos at irregular intervals.
As the output frames, we use a background image of the recording location that contains no persons.
Fig.~\ref{fig:sample}(a)(b) illustrates replacement.
Note that $V_{All}$ in this experiment is recorded on a single occasion;
in practice, $V_{All}$ should span multiple recording dates (see Section~\ref{sec:discussion}).

\subsection{Evaluation Procedure}
\label{sec:procedure}

\pheading{Released segments and area.}
We use 50 consecutive frames as the released segment $P$, i.e., $|P| = 50$,
and prepare five released segments starting at frames 1, 100, 200, 300, and 400,
each containing 25 to 40 persons.
For the area count error, we use the rectangular area shown in Fig.~\ref{fig:sample}(c).
A person skeleton is regarded as being in the area when its lowest keypoint, i.e., its feet, lies inside the area.
For the counts over the entire segment,
we count the skeletons that appear at least once during $P$ for the total count,
and those whose feet enter the area at least once during $P$ for the area count,
counting each slot separately.

\pheading{Privacy parameter.}
Although Algorithm~\ref{alg:synth} is executed by the trusted data processor, i.e., in the central model,
its output exposes the randomized record of each slot directly to the adversary,
as in local differential privacy (LDP).
We therefore choose the range of $\epsilon$ with reference to a deployed LDP system:
Apple uses $\epsilon$ between 2 and 8 per donation, depending on the feature \cite{apple_dp}.
Since each slot corresponds to a single donation,
we evaluate $\epsilon \in \{1, 2, \ldots, 8\}$, which covers this range.
By Theorem~\ref{thm:vi}, we set $p = N / (N + e^{\epsilon} - 1)$ for each $\epsilon$.

\pheading{Baselines.}
We compare the proposed method with two baselines.
\emph{Random} replaces every slot, i.e., $p = 1$ ($\epsilon = 0$),
and serves as a reference for the error under the strongest privacy.
\emph{Laplace} releases the counts themselves by adding Laplace noise to the counts of the original video \cite{dwork2006calibrating}.
The two methods thus differ in where the counts are computed.
The proposed method outputs the synthetic video $V^*$ by Algorithm~\ref{alg:synth},
and we only count the person skeletons in $V^*$, without adding noise;
by post-processing, these counts satisfy the same guarantee as $V^*$.
Laplace instead counts the persons in the original video $V_P$ and then adds noise,
and outputs only the noisy counts, not a video.
To release the counts of all $|P| = 50$ frames under $\epsilon$-Video-Indistinguishability,
we add Laplace noise of scale $|P|/\epsilon$ to the count of each frame,
i.e., $\epsilon_c = \epsilon/|P|$ (Proposition~\ref{prop:laplace}).
The area count over the entire segment changes by at most one between neighboring videos,
i.e., has a sensitivity of 1, and is released by adding noise of scale $1/\epsilon$.
The total count over the entire segment equals the number of slots,
which is identical between neighboring videos; its sensitivity is thus $0$, and Laplace releases it without noise.
We round each noisy count to the nearest non-negative integer, which does not affect the guarantee.
The per-frame total counts, the per-frame area counts, and the area count over the entire segment
are released separately, each using the entire budget $\epsilon$, which favors Laplace.

\pheading{Procedure.}
For each $\epsilon$, we apply each method to the five released segments
and compute the total count error and the area count error,
both for every frame and over the entire segment (Section~\ref{sec:metrics}).
The per-frame errors are averaged over all $5 \times 50$ frames,
and the errors over the entire segment are averaged over the five segments.
We repeat this 10 times with different random seeds
and report the mean and standard deviation over the 10 trials.
For the proposed method and Random, the same seed is used for all $\epsilon$ within each trial.

\subsection{Results}
\label{sec:results}

\begin{figure}[t]
  \centering
  \includegraphics[width=\linewidth]{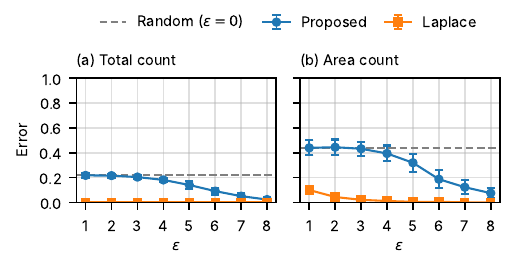}
  \caption{Total count error (a) and area count error (b) over the entire segment
  (mean and standard deviation over 10 trials).
  The dashed line indicates Random ($\epsilon = 0$).
  For the total count, Laplace releases the exact count because its sensitivity is 0.}
  \label{fig:whole}
\end{figure}

\begin{figure}[t]
  \centering
  \includegraphics[width=\linewidth]{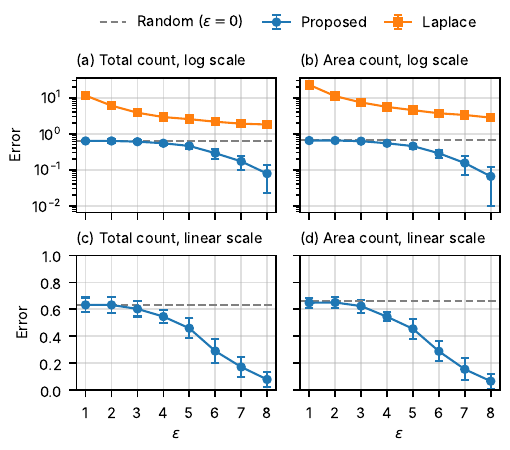}
  \caption{Per-frame total count error (a)(c) and area count error (b)(d)
  (mean and standard deviation over 10 trials).
  (a)(b) compare the proposed method with Laplace on a log scale;
  (c)(d) show the proposed method and Random ($\epsilon = 0$, dashed line) on a linear scale.}
  \label{fig:perframe}
\end{figure}

Fig.~\ref{fig:whole} shows the total count error and area count error over the entire segment,
and Fig.~\ref{fig:perframe} shows those per frame.
The standard deviations over the trials are at most 0.09 for the proposed method.

\pheading{Comparison with Random.}
For $\epsilon \le 3$, the errors of the proposed method are close to those of Random for all four metrics;
for example, the per-frame total count error is 0.60--0.63 for the proposed method and 0.63 for Random.
This is because $p \ge 0.925$ for $\epsilon \le 3$,
so that fewer than 8\% of the slots retain their original person.
For $\epsilon \ge 4$, the errors decrease as $\epsilon$ increases.

\pheading{Entire segment.}
As shown in Fig.~\ref{fig:whole}, the total count error and area count error of the proposed method
decrease from 0.22 and 0.44 at $\epsilon = 1$ to 0.024 and 0.075 at $\epsilon = 8$, respectively.
The total count error over the entire segment arises only from persons
already in the scene at the beginning of $P$ (Section~\ref{sec:tce}).
For these counts, Laplace outperforms the proposed method.
Its error for the total count is zero, since this count has a sensitivity of $0$
and is released without noise (Section~\ref{sec:procedure}).
Its error for the area count is 0.10 at $\epsilon = 1$ and at most 0.012 for $\epsilon \ge 4$,
since this single statistic, which has a sensitivity of $1$, is fixed in advance and released using the entire budget.
Laplace would remain more accurate for this statistic
even if $\epsilon$ were divided equally among the three statistics that require noise in our experiment.

\pheading{Per frame.}
As shown in Fig.~\ref{fig:perframe}(c)(d), the per-frame errors of the proposed method are larger
than those over the entire segment for every $\epsilon$ for the total count and for $\epsilon \le 7$ for the area count;
for example, at $\epsilon = 5$, the per-frame total count error and area count error are both 0.46,
compared with 0.14 and 0.32 over the entire segment.
A replacing skeleton enters the scene at the same time as the original person,
but it may stay for a different duration and follow a different path,
which affects the per-frame counts but not whether the skeleton appears in $P$ or enters the area.
For Laplace, however, the per-frame errors increase far more (Fig.~\ref{fig:perframe}(a)(b)),
to 1.8--11.5 for the total count and 2.8--22.9 for the area count,
which are about 5 to 23 times and 10 to 43 times larger than those of the proposed method, respectively.
This is because, by Proposition~\ref{prop:laplace}, Laplace must use $\epsilon/|P|$ for each frame;
reporting counts at regular time intervals similarly requires dividing $\epsilon$ by the number of reports.

\pheading{Implications.}
For the synthetic video, in contrast, the privacy guarantee holds for the released video itself.
Therefore, the guarantee remains $\epsilon$ no matter how many counts for different areas or time windows
are computed from the synthetic video, or whether behavior analysis such as that in Section~\ref{sec:casestudy} is performed.
Laplace is preferable when only a few statistics are specified in advance,
whereas the synthetic video is suited to analyses that require many statistics or the motions of persons.

\subsection{Case Study: Behavior Analysis}
\label{sec:casestudy}

\begin{figure*}[t]
  \centering
  \includegraphics[width=0.8\textwidth]{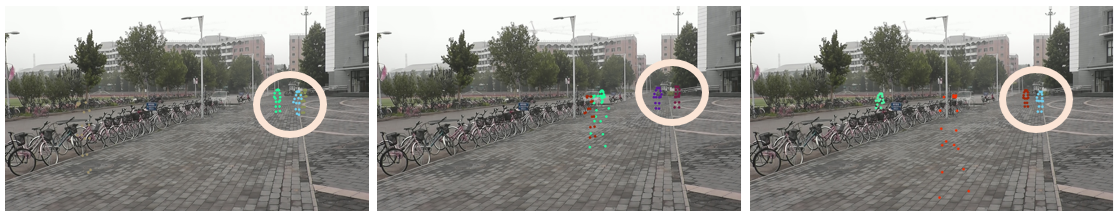}
  \caption{Frames of a synthetic video generated by the proposed method at three different times (from left to right).
  The circles indicate skeletons standing in the passage in front of the building.}
  \label{fig:casestudy}
\end{figure*}

Fig.~\ref{fig:casestudy} shows frames of a synthetic video at three different times.
Even after replacement, the synthetic video conveys how people behave at each location.
In the passage in front of the building on the right,
skeletons with their legs close together, suggesting that they are standing still,
appear at all three times, as circled in the figure.
This observation is possible because each skeleton in the synthetic video
is the entire motion sequence of a real person drawn at its own positions.
Moreover, since replacing skeletons are taken from the same camera,
such observations reflect the tendency of each location over the entire $V_{All}$,
rather than the behavior of a particular person at a particular time.
This kind of information cannot be obtained from the counts released by Laplace,
and it could be extracted automatically using skeleton-based action recognition \cite{duan2022revisiting,yan2018spatial}.

\section{Discussion and Limitations}
\label{sec:discussion}

\pheading{Interpreting {\boldmath$\epsilon$}.}
The proposed method improves over Random only for $\epsilon \ge 4$ (Section~\ref{sec:results}),
where the plausible deniability it provides is limited;
for example, an adversary with a prior belief of $1/2$ that $id_T$ appeared
can raise this belief to at most $e^{4} / (1 + e^{4}) \approx 0.98$ at $\epsilon = 4$.
This trade-off can be mitigated by reducing $N$.
However, the improvement is only logarithmic in $N$,
and $N$ cannot be smaller than the number of persons in the released segment.
The choice of $\epsilon$ is thus a trade-off between privacy and utility
and should take into account how sensitive the recording location is.
We discuss how to construct $V_{All}$ with a small $N$ in the next paragraph.

\pheading{Construction of $V_{All}$.}
In our experiment, $V_{All}$ is recorded on a single occasion,
so a replacing skeleton comes from a time close to the released segment.
Denying presence at a particular time is not convincing if the individual was at the same location shortly before or after;
in practice, $V_{All}$ should therefore span multiple recording dates.
However, for a fixed $p$, $\epsilon$ increases with $N$,
so a long $V_{All}$ containing many persons requires a larger $p$, and hence lower utility, to achieve the same $\epsilon$.
One way to balance these requirements is to construct $V_{All}$ by sampling short time windows from multiple dates,
which keeps $N$ small while drawing the candidates from different dates.
The windows must be chosen independently of who appears in the video, e.g., at predetermined or random times,
and the resulting $N$ is regarded as public information, as in Section~\ref{sec:privacy}.

\pheading{Scope of deniability.}
Since skeletons are replaced only with those from the same camera,
the synthetic video does not hide the fact that an individual visited the recording location at some point;
it obscures only when the individual was there.
Replacing skeletons with those from other locations could also hide the visit itself,
but the replaced motions would then be inconsistent with the scene and would add noise to the analysis.

\section{Related Work}
\label{sec:related}

\pheading{Skeleton and full-body anonymization.}
Several methods aim to prevent identification from skeletons or full-body appearance.
Carr et al.\cite{carr2025privacy} transfer the motion of a user onto a dummy skeleton
and use adversarial learning to suppress identifying information.
Carr et al.\cite{carr2025explanation} add Gaussian noise to each joint to satisfy $(\epsilon, \delta)$-differential privacy,
where the noise is calibrated using the contribution of each joint to identification computed from an identification model;
since the calibration relies on a particular model rather than a data-independent sensitivity,
the resulting guarantee depends on that model.
Hanisch et al.\cite{hanisch2026pantomime} anonymize full-body motion sequences using foundation motion models
and evaluate privacy by identification accuracy.
Hukkel{\aa}s and Lindseth \cite{hukkelaas2023deepprivacy2} replace the face and body of each person
with a realistic synthesized person using a generative model, without a formal privacy guarantee.
These methods aim to make each skeleton or person difficult to identify,
whereas our method guarantees that an identified individual can plausibly deny having been at the location at that time;
the two approaches are thus complementary and could be combined.

\pheading{Location and trajectory privacy.}
Andr\'es et al.\cite{andres2013geo} proposed Geo-indistinguishability, an extension of differential privacy for location data.
Methods for generating differentially private synthetic trajectories have also been proposed \cite{wang2023privtrace, gursoy2018utility, du2023ldptrace}.
These methods protect locations and long-range movement histories under privacy notions different from ours;
while they preserve movement paths, they do not address how each person behaves at a particular location,
which is the focus of our work.

\pheading{Obfuscation of identifiable regions.}
Other studies apply differentially private obfuscation to specific identifiable regions,
such as faces \cite{fan2019practical, reilly2021comparative} and eye images \cite{john2020let}.
Unlike these studies, we target videos capturing many unspecified persons.
Differential privacy has also been applied to training video models \cite{luo2024differentially},
which protects training data rather than releasing the data itself.

\section{Conclusion}
\label{sec:conclusion}

In this paper, we proposed \textsc{PerturbationCity}, a system that generates privacy-preserving synthetic videos
from the output of a person tracking system, enabling the secondary use of tracking videos for behavior analysis.
Rather than preventing identification from skeletons,
we obscure the link between an identified individual and the time and location of their appearance,
and we formalized this goal as Video-Indistinguishability, i.e., differential privacy
that protects each person's entire appearance in the scene rather than a single frame.
The proposed algorithm replaces each person skeleton in the released segment, with probability $p$,
with that of a person sampled uniformly at random from the entire video,
and we proved that it satisfies Video-Indistinguishability.

Experiments on the PRW dataset showed that the errors in person counts fall below those of Random for $\epsilon \ge 4$
and reach 0.024 to 0.078 at $\epsilon = 8$,
and that counts aggregated over the entire segment are less affected by replacement than per-frame counts.
When only person counts are needed, the same guarantee can also be achieved
by releasing the counts directly with the Laplace mechanism.
This approach was more accurate for a few pre-specified aggregates,
whereas the proposed method was more accurate for the per-frame counts
and, unlike released counts, also supports behavior analysis, as illustrated by our case study.
Hence, the Laplace mechanism is preferable when only a few statistics are specified in advance,
whereas the synthetic video is suited to analyses that require many statistics or the motions of persons.

Future work includes evaluating $V_{All}$ constructed from short time windows on multiple recording dates,
quantitatively evaluating behavior analysis on synthetic videos, for example, using skeleton-based action recognition,
and evaluating the proposed method on more cameras and datasets.

\begin{acknowledgment}
The authors used Claude (Anthropic), a generative AI tool,
to check the correctness of the proofs derived by the authors,
design the evaluation and revise its implementation,
survey related work, and assist in writing the manuscript.
All outputs of the tool were reviewed and verified by the authors,
who take full responsibility for the content of this paper.
\end{acknowledgment}

\bibliographystyle{plain}
\bibliography{_pc_survey}

\end{document}